\documentclass[11pt,a4paper]{article}

\usepackage[T1]{fontenc}
\usepackage{lmodern}
\usepackage[margin=27mm,includehead,headheight=14pt,headsep=13pt,footskip=19pt]{geometry}
\usepackage{mathtools,amssymb,amsthm}
\usepackage{microtype,booktabs,enumitem}
\usepackage{fancyhdr}
\usepackage{tikz}
\usetikzlibrary{calc,arrows.meta}
\usepackage[font=normalsize,labelfont=normalfont,labelsep=period]{caption}
\usepackage{hyperref}
\usepackage{bookmark}

\tikzset{
  every picture/.style={text=black,font=\normalfont\normalsize},
  dot/.style={circle,inner sep=0pt,minimum size=4pt,fill=black,draw=none},
  active/.style={circle,inner sep=0pt,minimum size=6pt,fill=white,
                 draw=black,line width=.9pt},
  annot/.style={inner sep=1pt},
  route/.style={line width=1.65pt,line cap=round},
  broken line/.style={line width=1.1pt,dash pattern=on 3pt off 2pt},
  dormant/.style={line width=.5pt,line cap=round},
  card/.style={rectangle,draw=black,fill=white,line width=.5pt,inner sep=3pt},
  spine/.style={line width=.8pt}
}
\hypersetup{
  pdftitle={A kernel lower bound for claw-free edge completion},
  pdfauthor={Hanchun Yuan},
  pdfsubject={Parameterized complexity of graph modification by edge addition},
  pdfkeywords={claw-free graphs, kernelization, edge completion, polynomial compression, cross-composition},
  pdflang={en},hidelinks,allbordercolors=black,pdfhighlight=/N}
\fancypagestyle{plain}{\fancyhf{}}
\setlist{leftmargin=*,itemsep=3pt,topsep=4pt,parsep=0pt}
\newtheorem{theorem}{Theorem}
\newtheorem{lemma}[theorem]{Lemma}
\newtheorem{corollary}[theorem]{Corollary}
\theoremstyle{definition}
\newtheorem{example}[theorem]{Example}
\newcommand{\cfec}{claw-free edge completion}
\newcommand{\maxcut}{Max-Cut}
\newcommand{\NP}{\mathrm{NP}}
\newcommand{\collapse}{\NP\subseteq\mathrm{coNP}/\mathrm{poly}}
\newcommand{\mc}{\operatorname{mc}}
\newcommand{\opt}{\operatorname{opt}}
\newcommand{\bit}{\{0,1\}}
\title{A kernel lower bound for\\[2pt]claw-free edge completion}
\author{Hanchun Yuan\\[3pt]
  \normalsize Zhejiang Normal University\\
  \normalsize\href{mailto:hanchunyuan@zjnu.edu.cn}{\texttt{hanchunyuan@zjnu.edu.cn}}}
\date{}
\makeatletter
\renewcommand{\@maketitle}{%
  \begin{center}
  {\LARGE\bfseries\@title\par}
  \vspace{12pt}
  {\large\begin{tabular}[t]{c}\@author\end{tabular}\par}
  \end{center}\par\vspace{2pt}}
\makeatother

\begin{document}
\maketitle

\begin{abstract}
In the claw-free edge completion problem, we ask whether one can add
at most $k$ edges to a given graph so that the resulting graph contains
no induced $K_{1,3}$. Cao, Rai, Sandeep and Ye conjectured that this problem
admits a polynomial kernel when parameterized by $k$. We prove that,
unless $\mathrm{NP}\subseteq\mathrm{coNP}/\mathrm{poly}$, it admits
no polynomial compression and hence no polynomial kernel. The lower
bound holds even for two connected claw-free graphs joined by a
specified bridge, with all induced claws centered at the same vertex.

Our OR-cross-composition from Max-Cut relies on a property of induced
path squares in claw-free graphs. If a vertex outside the path has a
neighbor at least ten steps from each end along the path, its neighbors
on the path form an interval of four to six vertices. For two adjacent
vertices with this property, the corresponding endpoints of the
intervals differ in index by at most three. We use this bound to encode
the choice of one of $t$ inputs in a binary tree with a budget polynomial
in the maximum input length and $\log t$.
\end{abstract}

\section{Introduction}\label{sec:intro}

Join two disjoint connected claw-free graphs by a single edge. Every
induced claw in the resulting graph contains that edge, so deleting it
eliminates all the claws. What if only edge additions are allowed?
Eliminating a claw requires joining two of its leaves. The new edge
may in turn create a claw farther from the bridge. We show that even
when all the original claws have the same center, this process can
encode a choice among arbitrarily many instances of an NP-complete
problem.

A \emph{claw} is an induced $K_{1,3}$, and its vertex of degree three
is its \emph{center}. For a finite simple undirected graph $G$, a
\emph{claw-free edge completion} is a set
$F\subseteq\binom{V(G)}{2}\setminus E(G)$ such that $G+F$ is claw-free.
In \cfec{}, given $G$ and an integer $k\ge 0$, we ask whether such a
set $F$ exists with $|F|\le k$. The parameter is $k$.

A \emph{polynomial compression} is a polynomial-time algorithm that maps
an instance with parameter $k$ to a string of length polynomial in $k$.
The string belongs to a fixed language if and only if the input is a
yes-instance. A \emph{polynomial kernel} is a compression whose output
is an equivalent instance of the same problem with parameter polynomially
bounded in $k$.

\begin{theorem}\label{thm:main}
Unless $\collapse$, \cfec{} admits no polynomial compression and hence
no polynomial kernel. This holds even for connected graphs $G$ with a
specified bridge $qz_0$ such that both components of $G-qz_0$ are
claw-free and $q$ is the only vertex of $G$ that is the center of a claw.
\end{theorem}

We allow all missing edges, including those between the components of
$G-qz_0$. Thus the lower bound holds even at edge-deletion distance one
from the class of claw-free graphs.

Taking complements gives a corollary for the \emph{co-claw}, the
disjoint union of a triangle and an isolated vertex.

\begin{corollary}\label{cor:coclaw}
Unless $\collapse$, co-claw-free edge deletion,
parameterized by the number of allowed deletions, admits no polynomial
compression, even when all induced co-claws have the same isolated vertex.
\end{corollary}
\begin{proof}
Complementation takes a claw to a co-claw and its center to the isolated
vertex. Since $\overline{G+F}=\overline G-F$, a compression for the
stated restriction would yield one for the instances of
Theorem~\ref{thm:main}.
\end{proof}

\subsection{Related work}

For fixed $H$, the $H$-free edge deletion, completion and editing
problems are fixed-parameter tractable by branching on an induced copy
of $H$~\cite{Cai}. For \cfec{}, branching on the three pairs of leaves
gives a $3^k |V(G)|^{O(1)}$-time algorithm. Since the co-claw has three edges,
the dichotomy of Aravind, Sandeep and Sivadasan~\cite{ASS} implies by
complementation that \cfec{} is NP-complete and, under the Exponential
Time Hypothesis, admits no $2^{o(k)}|V(G)|^{O(1)}$-time algorithm.

Cai and Cai~\cite{CC} established kernelization dichotomies for paths,
cycles and 3-connected forbidden graphs. For forbidden graphs on at
least five vertices, Marx and Sandeep~\cite{MS} reduced the classification
to finitely many cases. Cao, Rai, Sandeep and Ye~\cite[Section~1]{CRSY}
conjectured that the three claw-free edge modification problems admit
polynomial kernels. Yuan, Ke and Cao~\cite[Table~1 and Theorem~1.1]{YKC}
listed all three cases as open and gave a linear-vertex kernel for
paw-free completion. The paw is a triangle with a pendant edge.
Theorem~\ref{thm:main} settles the completion case under the stated
assumption. On these instances the deletion and editing optima are both
one.

\subsection{Outline of the proof}\label{sec:idea}

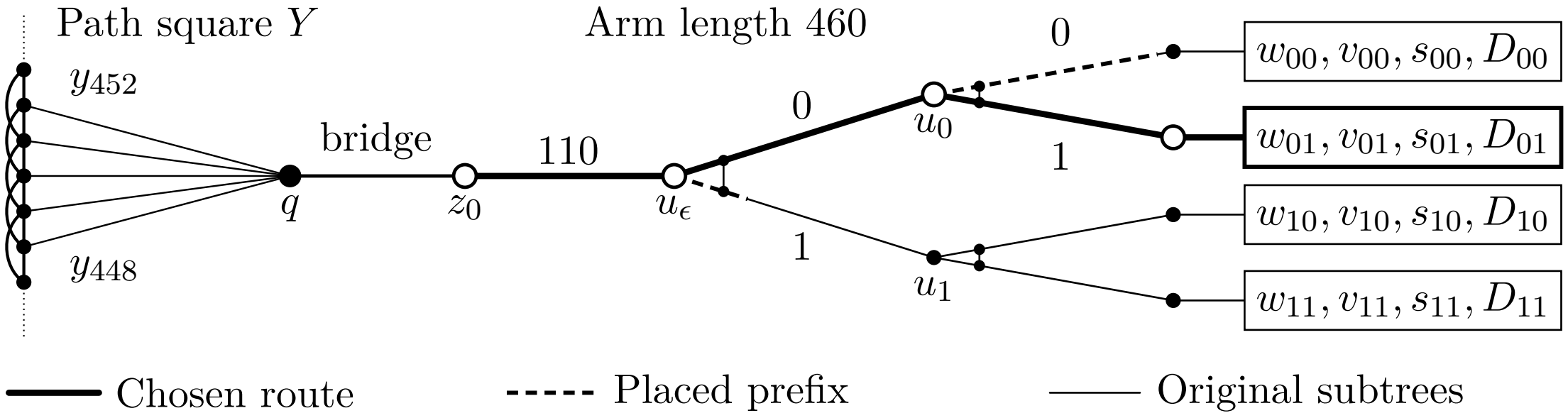
\begin{figure}[htbp]
\centering
\begin{tikzpicture}[x=1cm,y=1cm]
\node[annot] at (2.07,1.4) {Path square $Y$};
\foreach \i in {0,...,6}{
 \coordinate (p\i) at (.54,{.33*(\i-3)});
}
\foreach \i [evaluate=\i as \j using int(\i+1)] in {0,...,5}{\draw[spine] (p\i)--(p\j);}
\foreach \i [evaluate=\i as \j using int(\i+2)] in {0,...,4}{\draw[spine] (p\i) to[bend left=56] (p\j);}
\draw[densely dotted] (.54,.99)--(.54,1.52) (.54,-.99)--(.54,-1.52);
\coordinate (q) at (3.02,0);
\foreach \i in {1,...,5}{\draw[line width=.46pt] (p\i)--(q);}
\foreach \i in {0,...,6}{\node[dot] at (p\i) {};}
\node[annot] at (1.29,-.87) {$y_{448}$};
\node[annot] at (1.29,.87) {$y_{452}$};
\coordinate (z) at (4.65,0);
\coordinate (r) at (6.6,0);
\coordinate (a) at (9.02,.76);
\coordinate (b) at (9.02,-.76);
\draw[line width=.9pt] (q)--(z);
\node[annot] at (3.82,.33) {bridge};
\node[dot,minimum size=6pt] at (q) {};
\node[annot,below=4pt] at (q) {$q$};
\draw[route] (z)--(r)--(a)--(11.25,.36);
\draw[dormant] ($(r)!.28261!(b)$)--(b)--(11.25,-1.16);
\draw[dormant] ($(a)!.93478!(11.25,1.16)$)--(11.25,1.16);
\draw[dormant] (b)--(11.25,-.36);
\draw[broken line] (r)--($(r)!.28261!(b)$);
\draw[broken line] (a)--($(a)!.93478!(11.25,1.16)$);
\foreach \u/\v/\w in {r/a/b,a/{11.25,1.16}/{11.25,.36},b/{11.25,-.36}/{11.25,-1.16}}{
 \coordinate (one) at ($(\u)!.19!(\v)$);
 \coordinate (two) at ($(\u)!.19!(\w)$);
 \draw[dormant] (one)--(two);
 \node[dot,minimum size=3pt] at (one) {};
 \node[dot,minimum size=3pt] at (two) {};
}
\node[annot,above=2pt] at (5.61,0) {$110$};
\node[annot] at (7.08,1.40) {Arm length $460$};
\node[annot,above=1pt] at (7.79,.46) {$0$};
\node[annot,below=1pt] at (7.79,-.46) {$1$};
\node[annot] at (10.20,1.34) {$0$};
\node[annot] at (10.20,.18) {$1$};
\foreach \v/\s in {z/{z_0},r/{u_\epsilon},a/{u_0}}{
 \node[active] at (\v) {};
 \node[annot,below=4pt] at (\v) {$\s$};
}
\node[dot] at (b) {};
\node[annot,below=4pt] at (b) {$u_1$};
\foreach \x/\addr in {1.16/00,-.36/10,-1.16/11}{
 \coordinate (tip) at (11.25,\x);
 \draw[dormant] (tip)--(11.98,\x);
 \node[dot] at (tip) {};
 \node[card,minimum width=2.86cm] at (13.39,\x) {$w_{\addr},v_{\addr},s_{\addr},D_{\addr}$};
}
\draw[route] (11.25,.36)--(11.98,.36);
\node[active] at (11.25,.36) {};
\node[card,line width=1.1pt,minimum width=2.86cm] at (13.39,.36) {$w_{01},v_{01},s_{01},D_{01}$};
\draw[route] (.4,-2.02)--(1.24,-2.02);
\node[annot,anchor=west] at (1.35,-2.02) {Chosen route};
\draw[broken line] (5.04,-2.02)--(5.88,-2.02);
\node[annot,anchor=west] at (5.99,-2.02) {Placed prefix};
\draw[dormant] (10.1,-2.02)--(10.94,-2.02);
\node[annot,anchor=west] at (11.05,-2.02) {Original subtrees};
\end{tikzpicture}
\caption{Four inputs at the leaves of a subdivided binary tree. The
heavy line marks the path to leaf $01$. Dashed segments show the portions
of the other arms used in the completion. At each fork the short
transverse edge joins the first vertices of the two arms.}
\label{fig:tree}
\end{figure}

We combine $t$ instances of unweighted \maxcut{} into a graph that has a
completion within budget if and only if some input has a cut of the
required size. The budget must be polynomial in the maximum input length
and $\log t$. To avoid adding an edge for every input, we arrange the
instances as in Figure~\ref{fig:tree}.

\paragraph{Propagation.}
On one side of the bridge we replace each vertex of a path square $Y$
by a large clique of true twins. Averaging allows us to choose one vertex
per clique so that $Y$ remains induced. An exterior vertex adjacent to
an interior vertex of $Y$ has a short interval of neighbors in $Y$.
While the interval stays in the interior, it propagates to each exterior
neighbor, with each endpoint moving at most three positions per step.

\paragraph{Selection.}
On the other side of the bridge, each fork of the binary tree has two long arms.
Along each arm we increase the clique size twice, first ruling out
edges to the left end of $Y$ and then to the right end. The first
increase occurs earlier on one arm, the second earlier on the other.
Whatever the position of the parent's interval, at least one arm retains
contact with $Y$ all the way to the child. Conversely, we can choose
either child by positioning the interval so that the other arm loses
contact before the relevant increase. This affects only a bounded
number of tree vertices per level.

\paragraph{Encoding a cut.}
At the selected leaf each vertex representing the input has three
possible intervals. Vertices with either of the first two intervals
must form a clique, as must those with the third. We use the complement
of a suitable graph so that the edges needed to form the two cliques
correspond to the edges outside a cut. Placing the cliques one unit apart
on a line allows arbitrary adjacencies between them without creating a claw.

\section{Preliminaries}\label{sec:prelim}

\subsection{A restricted cut problem}

For a graph $Q$, let $\mc(Q)$ denote its maximum cut size and
$\delta_2(Q)$ the minimum number of monochromatic edges over all
colorings $V(Q)\to\bit$. Either color class may be empty. Thus
$\delta_2(Q)=|E(Q)|-\mc(Q)$. At each leaf we use a graph $Q$ with an
ordered partition $(S,L,R)$ of $V(Q)$ satisfying two conditions.
\begin{enumerate}[label=\textnormal{(\roman*)}]
\item The sets $S,L,R$ are independent and $Q$ is triangle-free.\label{item:indep}
\item For every $x\in S$, the open neighborhood $N_Q(x)$ is a vertex
cover of $Q-S$.\label{item:cover}
\end{enumerate}
Thus each $x\in S$ is adjacent to exactly one endpoint of every edge of
$Q-S$. We use this fact to attach a path to $\overline Q$ without
creating a claw.

\begin{lemma}\label{lem:source}
Given an unweighted simple graph $X$ with $n$ vertices and $m$ edges
and an integer $b$ with $1\le b\le m$, one can construct in polynomial
time a graph $Q$ of order $a\ge1$ with a partition as above and an
integer $0\le d\le\binom{a}{2}$ such that
\[
             \mc(X)\ge b\quad\Longleftrightarrow\quad \delta_2(Q)\le d.
\]
Both $a$ and $d$ depend only on $n,m,b$.
\end{lemma}

The proof in Appendix~\ref{app:source} replaces zeros in a signed
incidence matrix by Hadamard blocks. Each resulting sign determines
which side of a complete bipartite component of $Q-S$ is adjacent to a
given vertex of $S$. We need only conditions~\ref{item:indep}
and~\ref{item:cover} in the main construction.

\subsection{Representing edge costs by true twins}\label{sec:twins}

Give each vertex $v$ of a \emph{representative graph} $R_0$ a positive
integer weight $\omega(v)$. Its \emph{expansion} replaces $v$ by a
clique $C_v$ of order $\omega(v)$ and each edge $uv$ by all edges
between $C_u$ and $C_v$. Adding $uv$ to $R_0$ costs $\omega(u)\omega(v)$.

\begin{lemma}\label{lem:twins}
The minimum size of a claw-free edge completion of the expansion equals the
minimum cost of a claw-free edge completion of the representative graph.
\end{lemma}
\begin{proof}
The vertices of $C_v$ are true twins, that is, their closed neighborhoods
coincide. A claw has no true twins, so expansion preserves claw-freeness.
A completion of $R_0$ of cost $c$ thus expands to one of size $c$.

Conversely, fix a completion of the expansion. Choose one vertex from
each $C_v$ independently and uniformly at random. These vertices induce
a claw-free supergraph of $R_0$. For a nonedge $uv$ of $R_0$, let $c_{uv}$
count the edges added between $C_u$ and $C_v$. The expected contribution
of $uv$ to the cost of the induced completion is
\[
      \omega(u)\omega(v)\,\frac{c_{uv}}{\omega(u)\omega(v)}=c_{uv}.
\]
Summing over the nonedges gives the size of the original completion.
Some choice of representatives therefore has cost at most this size.
\end{proof}

\subsection{Contacts with an induced path square}\label{sec:contacts}

For integers $i\le j$, write $[i,j]=\{i,i+1,\ldots,j\}$. Let $Y$ be the
square of the path $y_0,\ldots,y_M$, where $M\ge20$. Thus $y_i y_j$ is
an edge if and only if $1\le |i-j|\le2$. Suppose that $Y$ is an induced
subgraph of $G$. For each \emph{exterior vertex} $x\in V(G)\setminus V(Y)$,
define its set of \emph{contacts} by
\[
        J(x)=\{i\in[0,M]\mid xy_i\text{ is an edge}\}.
\]
If $J(x)\ne\varnothing$, write $\ell_x=\min J(x)$ and $r_x=\max J(x)$.

\begin{lemma}[Contact intervals]\label{lem:interval}
Suppose $G$ is claw-free. Fix an exterior vertex $x$ and put $I=[10,M-10]$.
\begin{enumerate}[label=\textnormal{(\alph*)}]
\item If $J(x)$ meets $I$, it consists of four to six consecutive indices.
\item If $\varnothing\ne J(x)\subseteq I$ and $z$ is an exterior neighbor
of $x$, then $J(z)$ meets $I$ and
\begin{equation}\label{eq:speed}
              |\ell_z-\ell_x|\le3,\qquad |r_z-r_x|\le3 .
\end{equation}
\end{enumerate}
\end{lemma}
\begin{proof}
Three indices in $J(x)$ differing pairwise by at least three would give
a claw centered at $x$. Consider a component of $Y[N_G(x)\cap V(Y)]$
containing some $y_i$ with $i\in I$. Let $\ell$ and $r$ be its extreme
indices. Consecutive indices differ by at most two. If $r-\ell\ge7$,
the first index exceeding $\ell+2$ is at most $\ell+4$ and forms a
forbidden triple with $\ell$ and $r$. Hence $r-\ell\le6$, which gives
$\ell\ge4$ and $r\le M-4$.

\begin{figure}[htbp]
\centering
\begin{tikzpicture}[x=1cm,y=1cm]
\foreach \offset/\a/\b/\middle in {0/-2/1/0,7.85/-1/3/1}{
\begin{scope}[xshift=\offset cm]
\foreach \i in {-2,...,4} {
  \coordinate (p\i) at ({.37+(\i+2)*1.03},0);
}
\ifnum\middle=0
  \draw[thin] (p-2)--(p0) (p1)--(p4);
  \draw[line width=1.2pt] (p0)--(p1);
  \draw[line width=1.2pt] (p-2) to[bend left=22] (p0);
  \def\lowerarcs{-1,0,1,2}
\else
  \draw[thin] (p-2)--(p4);
  \draw[line width=1.2pt] (p-1) to[bend left=22] (p1) to[bend left=22] (p3);
  \def\lowerarcs{-2,0,2}
\fi
\foreach \i [evaluate=\i as \j using int(\i+2)] in \lowerarcs {
  \draw[thin] (p\i) to[bend right=34] (p\j);
}
\coordinate (x) at ($(p\middle)+(0,1.32)$);
\draw[route] (p\middle)--(x);
\draw[broken line] (x)--(p\b);
\draw[dotted,line width=.8pt,line cap=round] (x)--(p\a);
\foreach \i/\s in {-2/{\ell-2},-1/{\ell-1},0/\ell,1/{\ell+1},2/{\ell+2},3/{\ell+3},4/{\ell+4}}{
 \node[dot] at (p\i) {};
 \node[annot,anchor=north] at ($(p\i)+(0,-.41)$) {$\s$};
}
\node[active] at (p\middle) {};
\node[dot,minimum size=5.5pt] at (p\b) {};
\node[dot,minimum size=5.5pt] at (p\a) {};
\node[dot,minimum size=5.5pt] at (x) {};
\node[annot,above=4pt] at (x) {$x$};
\end{scope}}
\draw[thin] (7.38,-.95)--(7.38,1.52);
\node[annot] at (3.45,-1.17) {Center $y_\ell$};
\node[annot] at (11.30,-1.17) {Center $y_{\ell+1}$};
\end{tikzpicture}
\caption{The first four contacts. In each panel the dotted line indicates
a nonedge. The dashed edge is necessary to exclude a claw at the indicated
center. Only the relevant edges incident with $x$ are shown.}
\label{fig:window}
\end{figure}
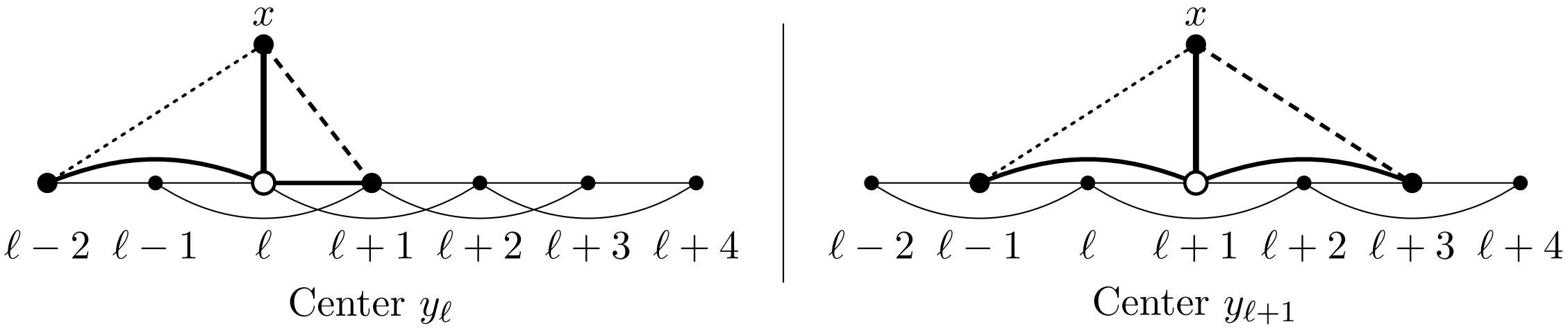

Neither $\ell-2$ nor $\ell-1$ is a contact, since either would belong to
the same component as $\ell$. For $i=\ell+1,\ell+2$, the neighbors
$x,y_{\ell-2},y_i$ of $y_\ell$ force the edge $xy_i$, as $y_{\ell-2}$
is adjacent to neither of the others. Applying the same argument at
$y_{\ell+1}$ to $x,y_{\ell-1},y_{\ell+3}$ gives $\ell+3\in J(x)$
(Figure~\ref{fig:window}).

By symmetry $[r-3,r]\subseteq J(x)$. A vertex corresponding to a contact
in another component, or to one of index at least $\ell+6$, would form
an independent triple with $y_\ell,y_{\ell+3}$. Thus $r\le\ell+5$,
and the two intervals of four contacts cover $[\ell,r]$. This proves (a).

For (b), $z$ must be adjacent to $y_{\ell_x}$ or $y_{\ell_x+3}$ to
exclude a claw centered at $x$. Thus $J(z)$ meets $I$. In fact,
\eqref{eq:speed} holds whenever both contact sets meet $I$. By (a)
both are intervals. Applying the same argument to the first and last
four contacts of $x$ gives $\ell_z\le\ell_x+3$ and $r_z\ge r_x-3$.
Interchanging $x$ and $z$ gives the other two inequalities.
\end{proof}

\section{The construction}\label{sec:construction}

Let $t\ge1$. Suppose that we are given $t$ graphs of order $a\ge1$ with
partitions as in Section~\ref{sec:prelim} and a common threshold
$0\le d\le\binom a2$. Put $h=\lceil\log_2t\rceil$. Repeat the last graph
as necessary to obtain a list of length $2^h$. Index the list by the
words $\pi\in\bit^h$ in lexicographic order, and denote the graph at
position $\pi$ by $Q_\pi$ and its parts by $S_\pi,L_\pi,R_\pi$.
We construct an unweighted graph $G$ and an integer $k$ such that
\begin{equation}\label{eq:goal}
  G\text{ has a claw-free edge completion of size at most }k
  \quad\Longleftrightarrow\quad
  \min_{\pi\in\bit^h}\delta_2(Q_\pi)\le d .
\end{equation}

We choose the weights so that each edge added within the selected copy
of $\overline{Q_\pi}$ costs $B^{16}$ and each edge added between this
copy and $Y$ costs at least $B^{17}$. A single edge of cost $B^{18}$
would already exceed the budget. More precisely, put
\begin{equation}\label{eq:budget}
 \begin{aligned}
 p&=2000+1000h+a,\qquad B=p^2+1,\\
 k&=4aB^{17}+(d+1)B^{16}-1.
 \end{aligned}
\end{equation}
In the completion constructed in Section~\ref{sec:completeness}, at
most $p$ representatives are incident with new edges. Since $d+1\le B$
and $4a+1<B$, we have
\begin{equation}\label{eq:gap}
                 k<(4a+1)B^{17}<B^{18}.
\end{equation}
We now specify the representative graph and its vertex weights. Two
vertices are nonadjacent unless we explicitly join them. The output $G$
is the expansion defined in Section~\ref{sec:twins}.

\subsection{The two components and the bridge}

\paragraph{The path square.}
Let $Y$ be as in Section~\ref{sec:contacts}, with $M=1800$. We call
$[0,299]$, $[300,600]$ and $[601,1800]$ the left, middle and right
regions, respectively. Within the middle region we assign a smaller
weight to the six positions in $[447,452]$. More precisely, let
\begin{equation}\label{eq:weights}
 \omega(y_i)=
 \begin{cases}
 B^{15} & i\in[0,299],\\
 B^9 & i\in[447,452],\\
 2B^9 & i\in[300,600]\setminus[447,452],\\
 B^{12} & i\in[601,1800].
 \end{cases}
\end{equation}
Add a vertex $q$ of weight one and join it to $y_{448},\ldots,y_{452}$.
Thus $q$ and $y_{450}$ are true twins in the graph constructed so far.

\paragraph{The stem.}
Add a path $z_0,z_1,\ldots,z_{110}$ with $\omega(z_0)=1$ and
$\omega(z_j)=B^6$ for $j>0$. Join $q$ to $z_0$. This is the only edge
between $V(Y)\cup\{q\}$ and the rest of the graph. The vertex $z_{110}$
will be the root $u_\epsilon$ of the tree, where $\epsilon$ denotes
the empty word.

\begin{figure}[htbp]
\centering
\begin{tikzpicture}[x=1cm,y=1cm]
\def\scl{.028}
\foreach \row/\y/\a/\b in {0/1.10/90/440,1/0/140/390}{
 \node[annot,anchor=east] at (1.32,\y) {Arm $\row$};
 \draw[thin] (1.58,\y-.27) rectangle ({1.58+\scl*460},\y+.27);
 \foreach \x/\symbol in {\a/\lambda,\b/\rho}{
   \draw[line width=.9pt] ({1.58+\scl*\x},\y-.27)--({1.58+\scl*\x},\y+.27);
   \node[annot,above=1pt] at ({1.58+\scl*\x},\y+.27) {$\symbol_{\row}=\x$};
 }
 \node[annot] at ({1.58+.5*\scl*\a},\y) {$1$};
 \node[annot] at ({1.58+.5*\scl*(\a+\b)},\y) {$B^3$};
 \node[annot] at ({1.58+.5*\scl*(460+\b)},\y) {$B^6$};
}
\draw[-{Latex[length=2mm]}] (1.58,-.52)--(15,-.52);
\foreach \x in {1,100,200,300,400,460}{
 \draw ({1.58+\scl*\x},-.52)--++(0,-.10) node[annot,below] {$\x$};
}
\node[annot,anchor=west] at (15.03,-.52) {$j$};
\end{tikzpicture}
\caption{Vertex weights on the two arms as functions of the distance
$j$ from the parent. For $j\ge\lambda_i$ each contact with the left
region costs at least $B^{18}$. For $j\ge\rho_i$ the same lower bound
holds for contacts with the right region.}
\label{fig:timers}
\end{figure}
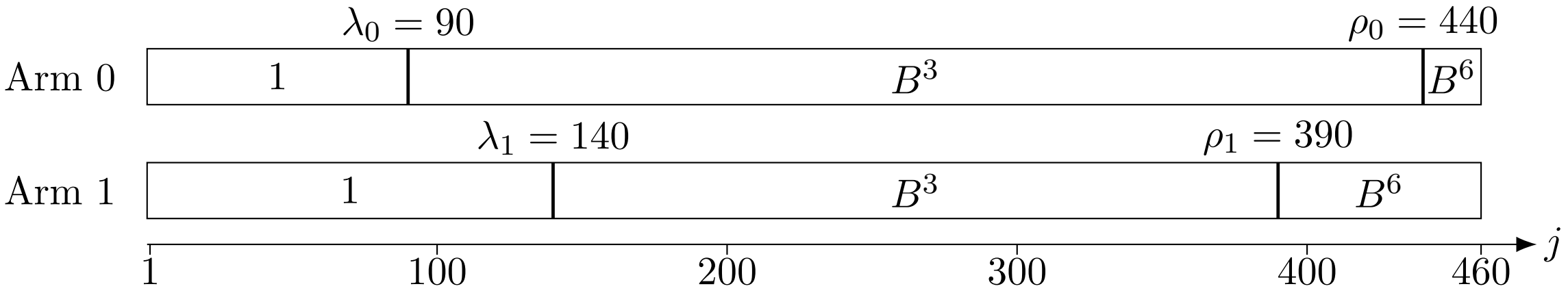

\paragraph{The forks.}
For each binary word $\sigma$ of length less than $h$, attach two paths
of length $460$ to $u_\sigma$. We call them the \emph{arms} of the fork
at $u_\sigma$. Arm $i$ ends at $u_{\sigma i}$ for $i\in\bit$. All new
vertices are distinct. Join the first vertex after $u_\sigma$ on one
arm to the first vertex after $u_\sigma$ on the other. Number the new
vertices of each arm from $1$ to $460$ in order of increasing distance
from $u_\sigma$. Put
\begin{equation}\label{eq:arm}
  (\lambda_0,\rho_0)=(90,440),\qquad
  (\lambda_1,\rho_1)=(140,390).
\end{equation}
The weight of vertex $j$ on arm $i$ is
\begin{equation}\label{eq:armweight}
  \omega_{i,j}=
   \begin{cases}
    1 & 1\le j<\lambda_i,\\
    B^3 & \lambda_i\le j<\rho_i,\\
    B^6 & \rho_i\le j\le460.
   \end{cases}
\end{equation}
In particular, every $u_\sigma$ has weight $B^6$. If $h=0$, the root
is the only leaf. Figure~\ref{fig:timers} compares the two arms.

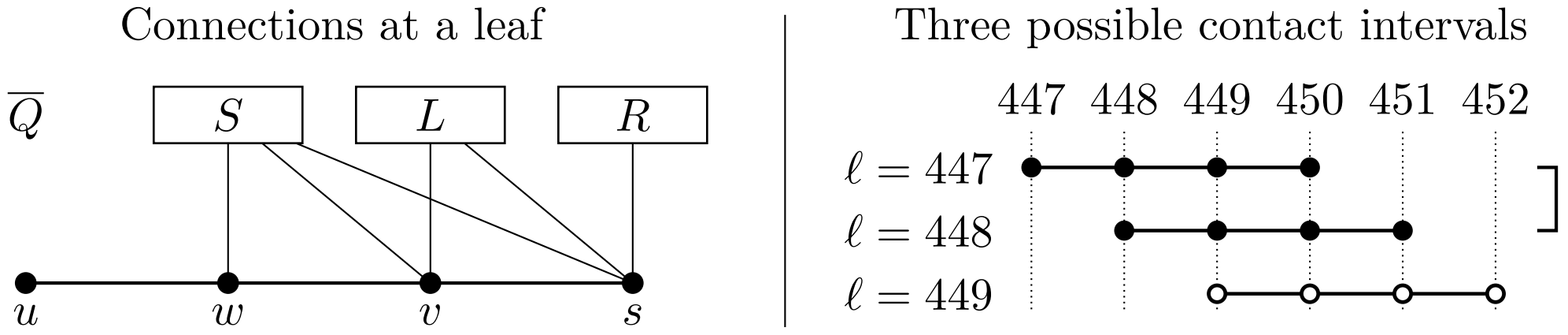
\begin{figure}[htbp]
\centering
\begin{tikzpicture}[x=1cm,y=1cm]
\node[annot] at (3.57,2.29) {\strut Connections at a leaf};
\foreach \x/\v in {1/u,2.7/w,4.4/v,6.1/s}{
  \coordinate (\v) at (\x,.15);
}
\draw[spine] (u)--(s);
\foreach \x/\part in {2.7/S,4.4/L,6.1/R}{
 \coordinate (\part) at (\x,1.56);
 \draw (\x,.15)--(\part);
}
\draw (v)--(S) (s)--(S) (s)--(L);
\foreach \v in {u,w,v,s}{
  \node[dot,minimum size=5.2pt] at (\v) {};
  \node[annot,below=4pt] at (\v) {$\v$};
}
\foreach \part in {S,L,R}{
 \node[card,minimum width=1.25cm] at (\part) {$\part$};
}
\node[annot] at (1,1.56) {$\overline{Q}$};
\draw[thin] (7.38,-.22)--(7.38,2.4);
\node[annot] at (10.96,2.29) {\strut Three possible contact intervals};
\foreach \i in {447,...,452}{
  \node[annot] at ({9.45+.78*(\i-447)},1.69) {$\i$};
  \draw[densely dotted] ({9.45+.78*(\i-447)},1.42)--++(0,-1.52);
}
\foreach \lo/\y in {447/1.12,448/.59,449/.06}{
  \node[annot,anchor=east] at (9.17,\y) {$\ell=\lo$};
  \draw[line width=.85pt] ({9.45+.78*(\lo-447)},\y)--++(2.34,0);
  \foreach \k in {0,1,2,3}{
    \ifnum\lo=449
      \node[active,minimum size=4pt] at ({9.45+.78*(\lo-447+\k)},\y) {};
    \else
      \node[dot,minimum size=4.8pt] at ({9.45+.78*(\lo-447+\k)},\y) {};
    \fi
  }
}
\draw[thick] (13.7,1.12)--(13.86,1.12)--(13.86,.59)--(13.7,.59);
\end{tikzpicture}
\caption{On the left, a line from a vertex to a box represents all
edges from that vertex to the indicated part. Edges within
$\overline{Q_\pi}$ are omitted. On the right are the three possible
contact intervals for data vertices at an active leaf. The bracket
groups the two intervals assigned the same color.}
\label{fig:terminal}
\end{figure}

\paragraph{The leaves.}
At each leaf $u_\pi$ attach a path $u_\pi,w_\pi,v_\pi,s_\pi$ of length
three. Give each new vertex weight $B^6$. Let $D_\pi$ be a disjoint
copy of $V(Q_\pi)$. Its elements, called \emph{data vertices}, have
weight $B^8$ and induce $\overline{Q_\pi}$. Identify the parts of $Q_\pi$
with their copies in $D_\pi$. Join the three new path vertices to the
data vertices as follows (see Figure~\ref{fig:terminal}).
\begin{equation}\label{eq:leaf}
 \begin{aligned}
 N(w_\pi)\cap D_\pi&=S_\pi,\\
 N(v_\pi)\cap D_\pi&=S_\pi\cup L_\pi,\\
 N(s_\pi)\cap D_\pi&=S_\pi\cup L_\pi\cup R_\pi .
 \end{aligned}
\end{equation}

\subsection{The initial claws}

\begin{lemma}\label{lem:bridge}
The expansion $G$ is connected and $qz_0$ is a bridge. Both components
of $G-qz_0$ are claw-free, and $q$ is the unique claw center in $G$.
\end{lemma}
\begin{proof}
First delete $qz_0$ from the representative graph. In $Y$, the
neighbors of each $y_i$ with indices less than $i$ form a clique, as
do those with indices greater than $i$. Thus $Y$ is claw-free. Adding
a true twin of $y_{450}$ preserves this property.

In the other component, each internal node and the first vertices of its
two arms form a triangle. Each vertex of this triangle has degree three
and two adjacent neighbors, so none can be the center of a claw. All
other vertices of the stem and the subdivided tree have degree at most
two. In particular, a leaf $u_\pi$ has only its predecessor and $w_\pi$
as neighbors.

Fix a leaf and suppress the subscript $\pi$. Each of $S,L,R$ induces
a clique in $\overline Q$. Since $Q$ is triangle-free, no three data
vertices are independent. It remains to consider the possible centers
in $\{w,v,s\}\cup D$.
\begin{itemize}
\item The neighborhood of $w$ is the union of the cliques $\{u\}$ and
$\{v\}\cup S$. Similarly, the cliques $\{w\}\cup S$ and $\{s\}\cup L$
cover the neighborhood of $v$. A claw centered at $s$ would have to
include $v$ and two data vertices nonadjacent to $v$ as leaves. Both
would belong to the clique $R$, a contradiction.
\item Suppose that a claw is centered at a data vertex $x$. At least
one leaf belongs to $\{w,v,s\}$. If $s$ were a leaf, then two other neighbors of
$x$ would have to be nonadjacent to $s$, whereas only $w$ could be.
If $v$ were a leaf, the other two would both belong to the clique $R$.
Thus the leaves must be $w$ and two nonadjacent data vertices outside
$S$. In particular, $x\in S$, and the two data vertices are the
endpoints of an edge of $Q-S$. By~\ref{item:cover}, $x$ is adjacent
in $Q$ to at least one endpoint. Hence it cannot be adjacent to both
in $\overline Q$.
\end{itemize}

Expansion preserves the connectivity and claw-freeness of both components.
Since $q$ and $z_0$ each have weight one, reinserting $qz_0$ gives a
bridge. Any claw must contain this edge and
have one of its endpoints as its center. The neighbors of $z_0$ other
than $q$ form a clique. The leaves of a claw centered at $q$ are $z_0$
and one vertex from each of two cliques $C_{y_i},C_{y_j}$ with
$448\le i<j\le452$ and $j-i\ge3$. The possible pairs of indices are
$(448,451)$, $(448,452)$ and $(449,452)$. Each clique has order $B^9$,
so there are exactly $3B^{18}$ claws, all centered at $q$.
\end{proof}

\section{Every feasible completion yields a cut}\label{sec:soundness}

Suppose that $G$ has a completion of size at most $k$. By
Lemma~\ref{lem:twins}, we can fix a completion of the representative
graph of cost at most $k$. Throughout this section, contact sets refer
to this completion. Each vertex of $Y$ has weight at least $B^9$, so
adding an edge within $Y$ would cost at least $B^{18}>k$. Thus $Y$
remains induced, and Lemma~\ref{lem:interval} applies with $I=[10,1790]$.

We call an exterior vertex $x$ \emph{active} if
$\varnothing\ne J(x)\subseteq[300,600]$. No exterior vertex of weight
at least $B^3$ had a neighbor in $Y$ before the completion. Such a vertex
cannot have a contact in the left region, since $B^3B^{15}=B^{18}$.
If its weight is at least $B^6$, it cannot have a contact in the right
region either, since $B^6B^{12}=B^{18}$. Consequently, any exterior
vertex of weight at least $B^6$ with a neighbor in $Y$ is active.

\clearpage

\begin{lemma}\label{lem:reach}
At least one leaf $u_\pi$ is active.
\end{lemma}
\begin{proof}
The vertices $y_{448}$ and $y_{452}$ are nonadjacent neighbors of $q$.
To exclude a claw centered at $q$, at least one of them must be adjacent
to $z_0$. By Lemma~\ref{lem:interval}(a), $J(z_0)$ is an interval
contained in $I$. Part~(b) now applies successively along the stem.
Since each $z_j$ with $j\ge1$ has weight $B^6$, all these vertices are
active, including the root.

Let $u_\sigma$ be an active internal node and write
$J(u_\sigma)=[\ell,r]$. Choose arm $0$ if $\ell\le450$ and arm $1$
otherwise. Regard the parent as vertex $0$ of this arm. Write
$[\ell_j,r_j]$ for the contact interval of vertex $j$ whenever it
exists. If all preceding intervals are nonempty and lie in $I$, then
Lemma~\ref{lem:interval}(b) guarantees that the next one exists.
By~\eqref{eq:speed},
\[
           \ell_j\ge\ell-3j,\qquad r_j\le r+3j .
\]
Substituting the values of $\lambda_i$ and $\rho_i$ gives the following
bounds. For arm $0$ we use $r\le\ell+5\le455$.
\begin{center}
\begin{tabular}{@{}ccll@{}}
\toprule
Arm $i$ & Parent bounds & $\ell_j$ for $j\le\lambda_i$ &
                         $r_j$ for $j\le\rho_i$\\
\midrule
$0$ & $\ell\ge300,\ r\le455$ & $\ge 300-3\cdot90=30$ &
                                  $\le455+3\cdot440=1775$\\
$1$ & $\ell\ge451,\ r\le600$ & $\ge 451-3\cdot140=31$ &
                                  $\le600+3\cdot390=1770$\\
\bottomrule
\end{tabular}
\end{center}
For $j\ge\lambda_i$ the weight of vertex $j$ implies $\ell_j\ge300$,
and for $j\ge\rho_i$ it implies $r_j\le600$. Together with the table,
these bounds imply by induction that every interval lies in $I$.
At $j=460$ it lies in the middle region, so the chosen child is active.
Repeating the argument yields an active leaf.
\end{proof}

\begin{lemma}\label{lem:decode}
If $u_\pi$ is active, then $Q_\pi$ has a two-coloring with $m_\pi$
monochromatic edges such that the cost of the fixed completion is at least
\[
                       4aB^{17}+m_\pi B^{16}.
\]
In particular, $\delta_2(Q_\pi)\le d$.
\end{lemma}
\begin{proof}
Apply Lemma~\ref{lem:interval}(b) along $u_\pi,w_\pi,v_\pi,s_\pi$
and then to each edge from $s_\pi$ to $D_\pi$. All these vertices
have weight at least $B^6$, so they are active. Each data vertex has at
least four contacts, each of cost at least $B^8 B^9=B^{17}$. Thus the
contacts alone cost at least $4aB^{17}$.

A fifth contact at any data vertex would raise this lower bound by at
least $B^{17}$. So would a contact outside $[447,452]$, since every
path vertex outside this interval has weight at least $2B^9$. Either
possibility contradicts~\eqref{eq:gap}. Thus each data vertex has exactly
four consecutive contacts, the first of which is $447$, $448$ or $449$.

Give $x\in D_\pi$ the first color if $\ell_x\in\{447,448\}$ and the
second if $\ell_x=449$. Let $x,x'$ be distinct vertices of the same
color and put $j=\max\{\ell_x,\ell_{x'}\}$. Since the two left endpoints
differ by at most one, both vertices are adjacent to $y_j$ and neither
is adjacent to $y_{j-2}$. If $xx'$ were absent, $x,x',y_{j-2}$ would be
the leaves of a claw centered at $y_j$. Hence each color class induces
a clique in the completed graph.

Originally $D_\pi$ induced $\overline{Q_\pi}$. Each monochromatic edge
of $Q_\pi$ thus requires a distinct new edge of cost $B^8B^8=B^{16}$
in addition to the contacts already counted. Comparing the resulting
bound with~\eqref{eq:budget} gives $m_\pi<d+1$.
\end{proof}

Lemmas~\ref{lem:reach} and~\ref{lem:decode} prove the forward implication
in~\eqref{eq:goal}. We allow arbitrary additions between different
arms or leaves. Only the cost at a single active leaf enters the bound.

\section{Constructing a completion from a cut}\label{sec:completeness}

Fix a leaf $u_\pi$ and a coloring of $Q_\pi$ with $m_\pi\le d$
monochromatic edges. We construct a completion of the representative
graph of cost less than $4aB^{17}+(m_\pi+1)B^{16}$. We \emph{place}
some vertices on the real line. With one exception for pairs of data
vertices, we join two placed vertices if and only if their distance is
at most one. All adjacencies involving unplaced vertices remain unchanged.

\subsection{Coordinates on the path square and the tree}

Place $y_j$ at $b_j$, where $b_0=0$ and, for $0\le j<1800$,
\begin{equation}\label{eq:gaps}
 b_{j+1}-b_j =
 \begin{cases}
     1/2 & 446\le j\le452,\\
     1001/3000 & \text{otherwise}.
 \end{cases}
\end{equation}
Any two consecutive gaps have sum at most one, and any three have sum
greater than one. Thus the distance rule gives precisely the edges
of $Y$. The gaps of length $1/2$ will determine the contacts of the
data vertices. Elsewhere the gaps are just over $1/3$, so a step of
one unit along the line covers nearly three positions on the path.

Place $q$ and $z_0$ at $b_{450}$. This preserves the bridge and all
original contacts of $q$. On the path from the root to $u_\pi$, place
each internal node at $b_{345}$ or $b_{555}$ according as the next bit
of $\pi$ is $0$ or $1$. Place $u_\pi$ at $b_{450}$. To place the stem,
start at $b_{450}$ and change the index by one at each step towards the
prescribed position of the root. Once there, keep the index fixed.
At most $105$ of the $110$ steps require a change. If $h=0$, all stem
vertices lie at $b_{450}$.

\begin{figure}[htbp]
\centering
\begin{tikzpicture}[x=1cm,y=1cm]
\draw[thin] (1.58,1.75)--(13.55,1.75);
\draw[route] (3.4,1.75)--(5.5,1.75);
\foreach \x/\lab in {1.58/0,3.4/300,5.5/600,13.55/1800}{
 \draw (\x,1.58)--(\x,1.92);
 \node[annot,above] at (\x,1.92) {$\lab$};
}
\node[annot,anchor=east] at (1.23,1.75) {$Y$};
\draw[densely dotted] (3.72,1.7)--(3.72,1.0) (5.18,1.7)--(5.18,.18);
\draw[thick,-{Latex[length=2.2mm]}] (3.72,1.0)--(.66,1.0);
\draw[thick,-{Latex[length=2.2mm]}] (5.18,.18)--(14.55,.18);
\node[active] at (3.72,1.0) {};
\node[active] at (5.18,.18) {};
\node[annot,anchor=west] at (3.91,1.0) {$b_{345}$};
\node[annot,anchor=east] at (4.99,.18) {$b_{555}$};
\node[annot,below=3pt] at (2.03,1) {$j=130<140$};
\node[annot,below=3pt] at (12.99,.18) {$j=430<440$};
\node[annot,anchor=west] at (6.22,1.16) {Choose $0$. Arm $1$ exits to the left.};
\node[annot,anchor=west] at (6.22,.63) {Choose $1$. Arm $0$ exits to the right.};
\end{tikzpicture}
\caption{On the initial segment of the unused arm, consecutive vertices
are one unit apart. The last placed vertex lies more than one unit
beyond the corresponding end of $Y$ before the relevant increase in
weight. The horizontal axis is not to scale.}
\label{fig:exits}
\end{figure}
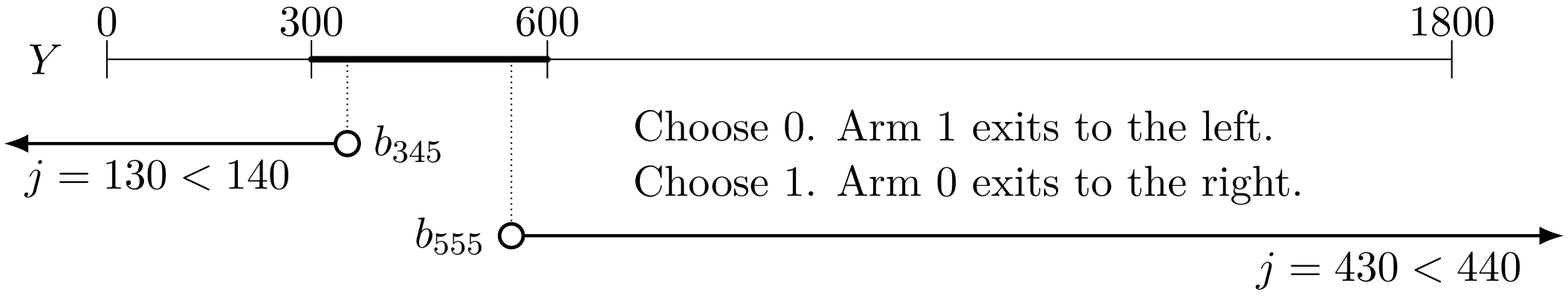

At each fork on the chosen path, place the first vertices of both arms
at the position of their parent. This preserves the edge between them.
On the chosen arm proceed as on the stem. At most $210$ changes of index
are needed in the remaining $459$ steps. On the other arm place only
an initial segment, as follows.
\begin{itemize}
\item If the next bit is $0$, place vertex $j$ of arm $1$ at
$b_{345}-(j-1)$ for $1\le j\le130$. The last coordinate is
\[
             b_{345}-129=345\cdot1001/3000-129<-1 .
\]
Every vertex of this segment has weight one since $130<\lambda_1=140$.
\item If the next bit is $1$, place vertex $j$ of arm $0$ at
$b_{555}+(j-1)$ for $1\le j\le430$. Since
\[
             b_{1800}-b_{555}=1245\cdot1001/3000<428 ,
\]
the last coordinate exceeds $b_{1800}+1$. Each vertex of this segment
has weight at most $B^3$ since $430<\rho_0=440$, and none has a contact
in the left region.
\end{itemize}
Leave the rest of each unused arm and all its descendants unplaced
(Figure~\ref{fig:exits}).

\subsection{The two positions for the data vertices}

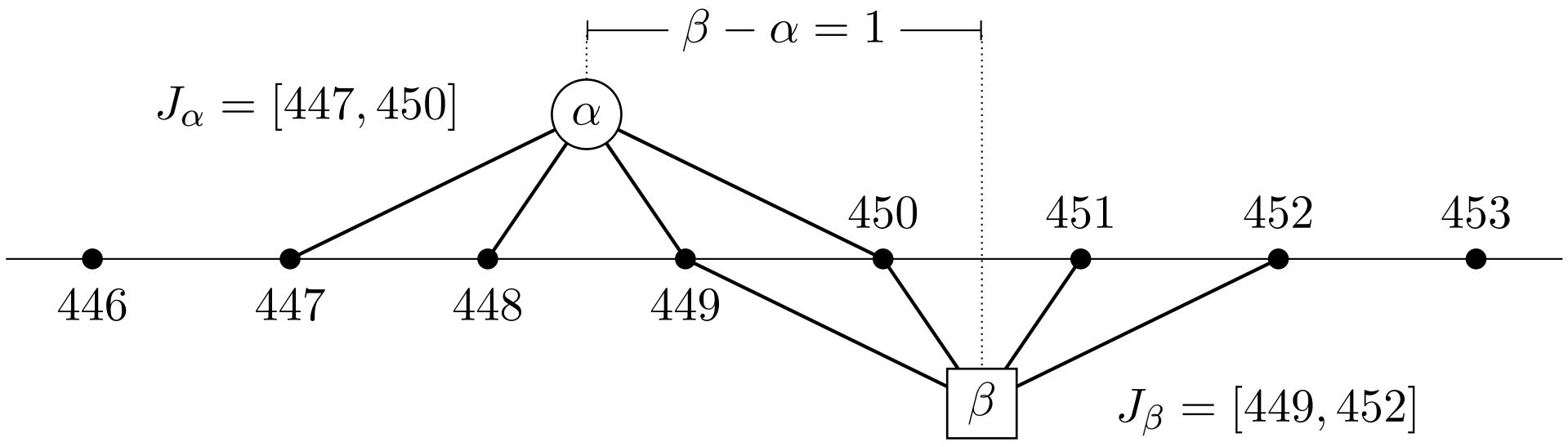
\begin{figure}[htbp]
\centering
\begin{tikzpicture}[x=1cm,y=1cm]
\foreach \i in {446,...,453}{
 \coordinate (p\i) at ({1.7+1.6*(\i-446)},0);
}
\coordinate (a) at ($(p448)+(.8,1.17)$);
\coordinate (b) at ($(p450)+(.8,-1.17)$);
\draw[thin] (1,0)--(13.6,0);
\draw[densely dotted] (5.7,1.81)--(a) (8.9,1.81)--(b);
\foreach \i in {447,...,450}{\draw[spine] (a)--(p\i);}
\foreach \i in {449,...,452}{\draw[spine] (b)--(p\i);}
\foreach \i in {446,...,453}{
  \node[dot,minimum size=4.8pt] at (p\i) {};
  \ifnum\i<450
    \node[annot,anchor=north] at ($(p\i)+(0,-.21)$) {$\i$};
  \else
    \node[annot,anchor=south] at ($(p\i)+(0,.21)$) {$\i$};
  \fi
}
\node[card,circle,inner sep=1.6pt,minimum size=16pt] at (a) {$\alpha$};
\node[card,inner sep=1.6pt,minimum size=16pt] at (b) {$\beta$};
\node[annot,anchor=east] at (4.72,1.23) {$J_\alpha=[447,450]$};
\node[annot,anchor=west] at (9.94,-1.23) {$J_\beta=[449,452]$};
\draw[{Bar[width=1.6mm]}-{Bar[width=1.6mm]}] (5.7,1.85)--(8.9,1.85)
 node[annot,midway,fill=white,inner sep=3pt] {$\beta-\alpha=1$};
\end{tikzpicture}
\caption{Each position gives four contacts. Adjacencies between the
two color classes are those of $\overline{Q_\pi}$. The vertical offsets
serve only to distinguish the two sets of contacts.}
\label{fig:colors}
\end{figure}

Place $w_\pi,v_\pi,s_\pi$ at $b_{450}$. Place the data vertices of the
first and second colors at $\alpha$ and $\beta$, respectively, where
\begin{equation}\label{eq:locations}
       \alpha=b_{448}+1/4,\qquad \beta=b_{450}+1/4 .
\end{equation}
The points $\alpha$ and $\beta$ are exactly one unit apart and both
lie within one unit of $b_{450}$. By~\eqref{eq:gaps} the corresponding
contact intervals are $[447,450]$ and $[449,452]$
(Figure~\ref{fig:colors}). Only data vertices can occupy these points.
Indeed, each point lies strictly between consecutive path coordinates,
and the placed portions of the unused arms lie outside
$(b_{345},b_{555})$.

The sole exception to the distance rule concerns pairs with one vertex
at $\alpha$ and the other at $\beta$. We retain the original adjacency
of each such pair. The rule makes each color class a clique and preserves
all original edges. Indeed, consecutive placed vertices on each path are
at most one unit apart, the first vertices on the two arms of each fork
on the chosen path have the same coordinate, and $w_\pi,v_\pi,s_\pi$
lie within one unit of every vertex of $D_\pi$.

\begin{lemma}\label{lem:clawfree}
The completed representative graph is claw-free.
\end{lemma}
\begin{proof}
First consider the subgraph induced by the placed vertices. We show that
the neighborhood of each vertex is the union of two cliques. Let $c$
be the coordinate of the vertex. If $c\ne\beta$, group its neighbors
according to whether their coordinates lie in $[c-1,c]$ or in $(c,c+1]$.
Each interval has length one, so a group can fail to be a clique only
if it contains vertices at both $\alpha$ and $\beta$. The half-open
interval cannot contain two points a unit apart. The closed interval
could contain both only if $c=\beta$.

If $c=\beta$, use $[c-1,c)$ and $[c,c+1]$. Neither interval contains
both $\alpha$ and $\beta$. Thus the placed vertices induce a claw-free
graph regardless of the edges between the two color classes.

The only edges between placed and unplaced vertices join the last
placed vertex of an unused arm to its successor. Let $x$ be such a
last placed vertex. All segments extending past the same end of $Y$
have the same final coordinate, more than one unit beyond that end.
Thus the coordinate of $x$ is either the minimum or the maximum of
all placed coordinates. Its placed neighbors form a clique, and it has
only one unplaced neighbor. Hence $x$ cannot be the center of a claw.

Finally, each unplaced vertex retains exactly its original neighbors,
and no edges between them have been removed. By the proof of
Lemma~\ref{lem:bridge}, no such vertex was originally the center of a
claw. This proves the assertion.
\end{proof}

\clearpage

\begin{lemma}\label{lem:charge}
The cost of the constructed completion is strictly less than
$4aB^{17}+(m_\pi+1)B^{16}$.
\end{lemma}
\begin{proof}
The edges from $D_\pi$ to $Y$ cost exactly $4aB^{17}$. Within $D_\pi$
the added edges are precisely the monochromatic edges of $Q_\pi$, of
total cost $m_\pi B^{16}$.

Every other new edge costs at most $2B^{15}$. Indeed, the stem, the
chosen path and $w_\pi,v_\pi,s_\pi$ lie between $b_{345}$ and $b_{555}$.
Only unused arms can reach the left or right region. Vertices of these
arms with contacts on the left have weight one, and those with contacts
on the right have weight at most $B^3$. Each remaining contact in the middle costs
at most $B^6\cdot 2B^9$. No new edge lies within $Y$. Outside $Y$,
each remaining new edge costs at most $B^8 B^6=B^{14}$.

All new edges join placed vertices. At each level we place $460$ vertices
on the chosen arm and at most $430$ on the other, giving at most
\[
           1801+1+111+(460+430)h+3+a\le p.
\]
By~\eqref{eq:budget}, the remaining edges together cost at most
$2\binom p2 B^{15}<B^{16}$.
\end{proof}

Since the cost is an integer and $m_\pi\le d$, it is at most $k$.
Lemma~\ref{lem:twins} now yields a completion of $G$ of size at most $k$,
proving the reverse implication in~\eqref{eq:goal}.

\section{The kernel lower bound}\label{sec:conclude}

An equivalence relation is \emph{polynomial} if it is decidable in
polynomial time and partitions the strings of length at most $s$ into
$s^{O(1)}$ classes. An \emph{OR-cross-composition}~\cite{BJK} maps $t\ge1$
strings from one class to a single parameterized instance in time
polynomial in their total length. The output must be a yes-instance
if and only if at least one input is a yes-instance. The parameter must
be polynomially bounded in the maximum input length plus $\log t$.

\begin{proof}[Proof of Theorem~\ref{thm:main}]
We start from unweighted \maxcut{} on simple graphs, which is
NP-complete~\cite{GJS}. We may require $1\le b\le m$ by replacing
trivial instances with $(K_2,1)$ or $(K_3,3)$ according to the answer.
Explicit vertex and edge lists ensure that the input length bounds
$n$ and $m$. Group valid encodings by $(n,m,b)$ and invalid strings
in a single class. This relation is polynomial, since at most $(s+1)^3+1$
classes contain strings of length at most $s$. For invalid strings
output $K_{1,3}$ with budget zero, center $q$ and any edge as the bridge.

Given $t$ valid instances from one class, apply Lemma~\ref{lem:source}
to obtain $Q_1,\ldots,Q_t$ with common parameters $a,d$. The required
equivalence follows from~\eqref{eq:goal}, and Lemma~\ref{lem:bridge}
gives the claimed restrictions on $G$. The number of representatives is
\[
  1802+111+920(2^h-1)+(a+3)2^h\le (1916+a)2^h .
\]
Each expands to at most $B^{15}$ vertices. Since $2^h<2t$, we obtain
\begin{equation}\label{eq:size}
       |V(G)|\le 2t(1916+a) B^{15},\qquad k<B^{18}.
\end{equation}
By Lemma~\ref{lem:source}, $a$ is polynomially bounded in the maximum
input length $s$. Since $h=\lceil\log_2t\rceil$ and
$B=(2000+1000h+a)^2+1$, the same holds for $k$ in terms of $s+\log t$.
We can output the full adjacency matrix, budget and specified bridge
in time polynomial in the total input length.

The theorem follows from the cross-composition lower bound~\cite{BJK}
based on the result of Fortnow and Santhanam~\cite{FS}.
Appendix~\ref{app:advice} gives a direct proof for compression to
an arbitrary fixed language.
\end{proof}

\subsection{Recovering the optimum}

Let $\opt(G)$ denote the minimum number of edges one must add to $G$
to make it claw-free. The construction also allows us to recover the
least value of $\delta_2$ among the input graphs from $\opt(G)$.

\begin{corollary}\label{cor:opt}
Let $G$ be the graph constructed in Section~\ref{sec:construction} and
put $\mu=\min_{\pi\in\bit^h}\delta_2(Q_\pi)$. Then
\[
  4aB^{17}+\mu B^{16}\le \opt(G)<4aB^{17}+(\mu+1)B^{16}.
\]
In particular, $\mu=\lfloor\opt(G)/B^{16}\rfloor-4aB$.
\end{corollary}
\begin{proof}
Neither $G$ nor $B$ depends on $d$. Take $d=\mu$ and choose a leaf
and a coloring attaining $\mu$. Lemma~\ref{lem:charge} gives the upper
bound. Hence an optimal completion has size at most $k$ for this choice
of $d$. By Lemmas~\ref{lem:twins}, \ref{lem:reach} and~\ref{lem:decode},
its size is at least $4aB^{17}+m_\pi B^{16}$ for some coloring at an
active leaf. Since $m_\pi\ge\mu$, the lower bound follows.
\end{proof}

\begin{example}\label{ex:cycle}
Let $Q$ be the cycle with edges $01,12,23,34,40$ and put $Q'=Q-01$.
Both graphs admit the partition $S=\{0,2\}$, $L=\{1,3\}$, $R=\{4\}$.
In either graph, deleting $S$ leaves only the edge $34$. Vertices $0$
and $2$ are adjacent to $4$ and $3$, respectively. The coloring in
Figure~\ref{fig:example} has one monochromatic edge in $Q$ and none
in $Q'$. Since $Q$ is an odd cycle, both colorings are optimal.

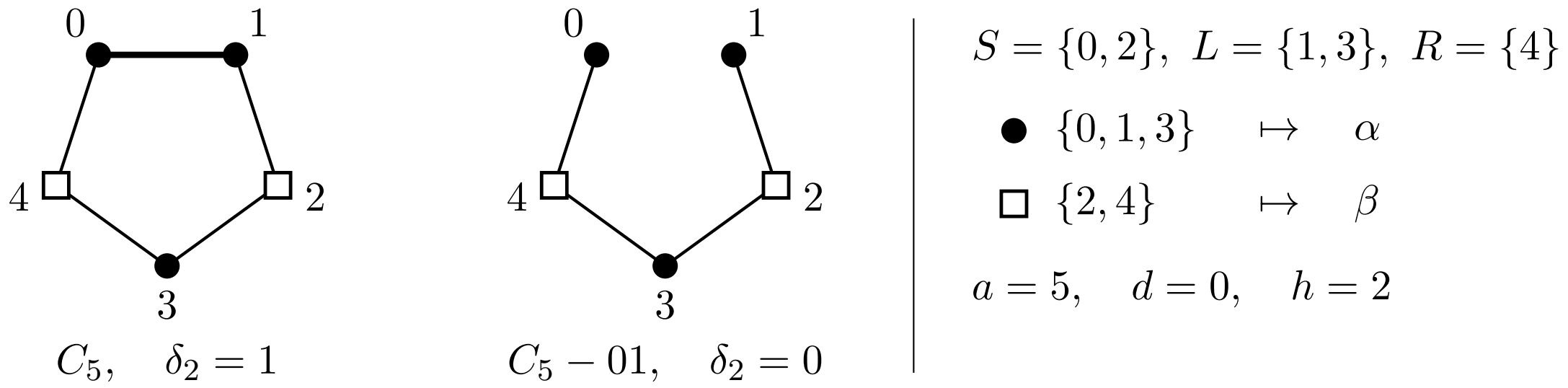
\begin{figure}[htbp]
\centering
\begin{tikzpicture}[x=1cm,y=1cm,
  first class/.style={dot,minimum size=6.6pt},
  second class/.style={rectangle,draw,fill=white,inner sep=0pt,
                       minimum size=6.6pt,line width=.9pt}]
\foreach \x/\tag in {1.88/1,6.45/0}{
  \begin{scope}[xshift=\x cm]
  \foreach \i in {0,...,4}{
    \coordinate (v\i) at ({1.07*cos(126-72*\i)},{1.07*sin(126-72*\i)});
  }
  \draw[spine] (v1)--(v2)--(v3)--(v4)--(v0);
  \ifnum\tag=1
    \draw[route] (v0)--(v1);
    \node[annot] at (0,-1.96) {$C_5,\quad \delta_2=1$};
  \else
    \node[annot] at (0,-1.96) {$C_5-01,\quad\delta_2=0$};
  \fi
  \foreach \i in {0,1,3}{\node[first class] at (v\i) {};}
  \foreach \i in {2,4}{\node[second class] at (v\i) {};}
  \foreach \i in {0,...,4}{
    \node[annot] at ({1.43*cos(126-72*\i)},{1.43*sin(126-72*\i)}) {$\i$};
  }
  \end{scope}
}
\draw[thin] (8.73,-2.05)--(8.73,1.2);
\node[annot,anchor=west] at (9.22,.92) {$S=\{0,2\},\ L=\{1,3\},\ R=\{4\}$};
\node[first class] at (9.65,.17) {};
\node[annot,anchor=west] at (9.98,.17) {$\{0,1,3\}$};
\node[annot,anchor=west] at (11.85,.17) {$\mapsto\quad\alpha$};
\node[second class] at (9.65,-.50) {};
\node[annot,anchor=west] at (9.98,-.50) {$\{2,4\}$};
\node[annot,anchor=west] at (11.85,-.50) {$\mapsto\quad\beta$};
\node[annot,anchor=west] at (9.22,-1.28) {$a=5,\quad d=0,\quad h=2$};
\end{tikzpicture}
\caption{Circles and squares denote the two colors. Deleting the edge
$01$ makes the coloring proper. At each leaf the data vertices induce
the complement of the corresponding graph.}
\label{fig:example}
\end{figure}

For the input $(Q,Q',Q)$ with $d=0$, repeating the last graph gives
four leaves. Only leaf $01$ corresponds to a graph with a proper
two-coloring (Figure~\ref{fig:tree}). Place the root at $b_{345}$,
$u_0$ at $b_{555}$ and $u_{01}$ at $b_{450}$. The first unused arm
extends to the left and the second to the right. The contacts of the
data vertices cost $20B^{17}$, and all other new edges together cost
less than $B^{16}$. For the input $(Q,Q,Q)$, every
coloring at every leaf has a monochromatic edge. The lower bound is
then $20B^{17}+B^{16}=k+1$.
\end{example}

\paragraph{Acknowledgments.}
This research was supported by the Zhejiang Provincial Natural Science
Foundation of China under Grant No.~ZCLQN25F0205 and the National Natural
Science Foundation of China under Grant No.~62602592.

\paragraph{Use of generative AI.}
OpenAI Codex was used to help develop the selector, check the proofs
and draw the figures.

\clearpage
\appendix

\section{Reduction to the restricted cut problem}\label{app:source}

We prove Lemma~\ref{lem:source} in two steps. First we express the
maximum cut size of $X$ in terms of a bilinear form and replace its
coefficient matrix by a sign matrix. For the connection between
\maxcut{} and optimization over sign matrices, see Gillis and
Vavasis~\cite{GV}. We give the construction and the estimates in detail
because we need the dimensions and threshold to depend only on $n,m,b$.
We then represent the sign matrix by a graph satisfying
conditions~\ref{item:indep} and~\ref{item:cover}. The final subsection
describes how to start the composition from 3-SAT.

\subsection{From incidence matrices to sign matrices}

For a real matrix $C$, put
\[
           \nu(C)=\max_{x_i,y_j\in\{-1,1\}}\sum_{i,j} C_{ij}x_i y_j .
\]
Orient the edges of $X$ arbitrarily and let $W$ be the resulting
$n\times m$ signed incidence matrix. Each column has one entry $+1$,
one entry $-1$ and zeros elsewhere. Fix the row signs. They determine
a cut of $X$, and we may choose the column signs independently. The
maximum contribution of a column is two if the corresponding edge
crosses the cut and zero otherwise. Hence
\begin{equation}\label{eq:incidence}
                        \nu(W)=2\mc(X).
\end{equation}

Let $H$ be the least power of two greater than $4n^2m^2$. Replace each
nonzero entry of $W$ by a constant $H\times H$ block of the same sign.
Replace each zero by the
Sylvester--Hadamard matrix of order $H$, obtained from $(1)$ by iterating
\[
        C\longmapsto
        \begin{pmatrix} C & C\\ C & -C\end{pmatrix}.
\]
The resulting sign matrix $M$ has $r=nH$ rows and $c=mH$ columns.
By induction, the columns of the Hadamard matrix are orthogonal and
have squared norm $H$. Its operator norm is therefore $\sqrt H$.
Since the two sign vectors restricted to a block each have Euclidean
norm $\sqrt H$, the absolute contribution of each Hadamard block is at
most $H^{3/2}$.

Fix row and column signs for $M$. For $1\le u,v\le H$, sum the signed
contributions of the $(u,v)$-entries of all constant blocks. This sum
is the value of the bilinear form for $W$ at a particular pair of sign
vectors, so it is at most $\nu(W)$.
Summing over the $H^2$ positions bounds the total contribution of the
constant blocks by $H^2\nu(W)$. Conversely, take sign vectors attaining
$\nu(W)$ and repeat each sign $H$ times. The contribution of the
constant blocks is then exactly $H^2\nu(W)$. Since there are at most
$nm$ Hadamard blocks, we obtain
\begin{equation}\label{eq:noise}
        |\nu(M)-H^2\nu(W)|\le nmH^{3/2}<H^2/2 .
\end{equation}
By~\eqref{eq:incidence}, either $\nu(W)\ge2b$ or $\nu(W)\le2b-2$.
The error bound in~\eqref{eq:noise} separates these two cases at the
midpoint of the scaled bounds. Thus
\begin{equation}\label{eq:sign}
  \mc(X)\ge b\quad\Longleftrightarrow\quad
  \nu(M)\ge T,\qquad T=H^2(2b-1).
\end{equation}

\clearpage

\subsection{From sign matrices to tripartite graphs}

\begin{proof}[Proof of Lemma~\ref{lem:source}]
Let $N=r+1$ and let $S$ be an independent set with one vertex for each
row of $M$. For each column $j$, introduce two independent sets $L_j$
and $R_j$ of size $N$ and add all edges between them. There are no
edges between different columns. Join row vertex $i$ to all vertices
of $L_j$ if $M_{ij}=+1$ and to all vertices of $R_j$ if $M_{ij}=-1$.
These are its only neighbors in column $j$. Put $L=\bigcup_jL_j$ and
$R=\bigcup_jR_j$ (Figure~\ref{fig:source}).

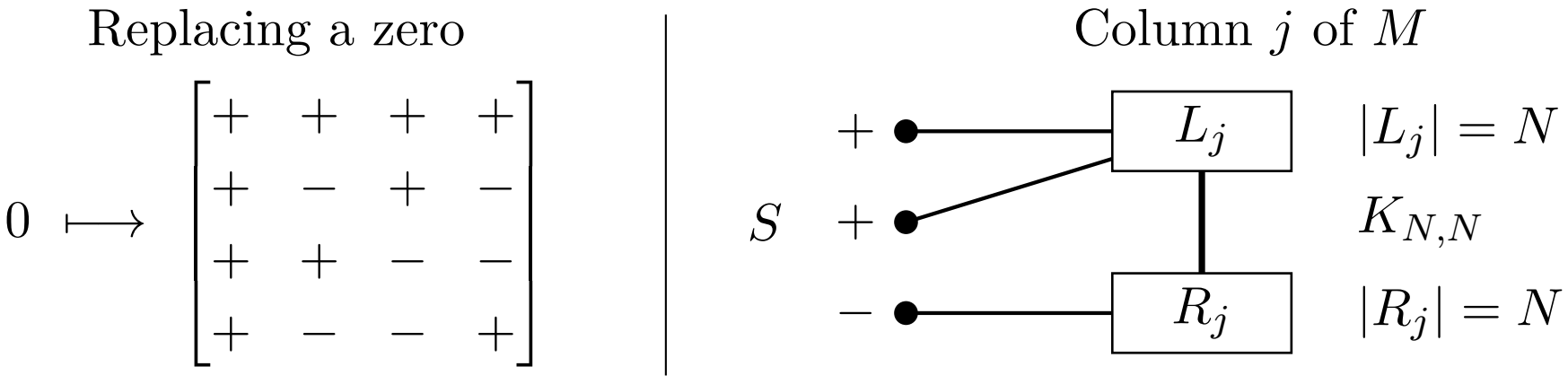
\begin{figure}[htbp]
\centering
\begin{tikzpicture}[x=1cm,y=1cm]
\node[annot] at (2.76,2.55) {Replacing a zero};
\node[annot] at (2.76,1.14) {$0\ \longmapsto\
  \begin{bmatrix}
     +&+&+&+\\
     +&-&+&-\\
     +&+&-&-\\
     +&-&-&+
  \end{bmatrix}$};
\draw[thin] (5.63,.02)--(5.63,2.68);
\node[annot] at (9.94,2.55) {Column $j$ of $M$};
\foreach \i/\y/\sign in {1/1.82/+,2/1.15/+,3/.48/-}{
  \coordinate (r\i) at (7.4,\y);
  \node[dot,minimum size=5pt] at (r\i) {};
  \node[annot,anchor=east] at (7.22,\y) {$\sign$};
}
\node[annot] at (6.36,1.15) {$S$};
\draw[spine] (r1)--(9.58,1.82) (r2)--(9.58,1.82) (r3)--(9.58,.48);
\draw[line width=1.35pt] (9.58,1.82)--(9.58,.48);
\node[card,minimum width=1.32cm] at (9.58,1.82) {$L_j$};
\node[card,minimum width=1.32cm] at (9.58,.48) {$R_j$};
\node[annot,anchor=west] at (10.68,1.82) {$|L_j|=N$};
\node[annot,anchor=west] at (10.68,1.15) {$K_{N,N}$};
\node[annot,anchor=west] at (10.68,.48) {$|R_j|=N$};
\end{tikzpicture}
\caption{The left panel illustrates the replacement of a zero by a
Hadamard block of order four. The order used in the reduction depends
on $n$ and $m$. In the right panel a line from a row vertex to a box
represents all edges from that vertex to the set in the box.}
\label{fig:source}
\end{figure}

The resulting graph $Q$ is tripartite with parts $S,L,R$. Each vertex
of $S$ is adjacent to exactly one endpoint of every edge of $Q-S$.
Thus its neighborhood is a vertex cover of $Q-S$, and it belongs to
no triangle. Since $Q-S$ is bipartite, $Q$ is triangle-free.

We claim that $Q$ has a maximum cut for which $L_j$ and $R_j$ are
monochromatic and have opposite colors for every $j$. Start with any
maximum cut. The vertices of $L_j$ are independent and have the same
neighbors. Assigning all of them the color that maximizes the number
of incident edges crossing the cut cannot decrease its size. Apply
this argument to all the sets $L_j$ and $R_j$ in turn. If the two sets
in some column now have the same color, reversing the color of one set
gains $N^2$ edges between the sets and loses at most $rN<N^2$ edges
incident with $S$. This contradicts maximality of the cut size.

Represent the two colors by signs. Write $x_i$ for the color of row
vertex $i$ and $-y_j$ for that of $L_j$. Every edge of $Q-S$ crosses
the cut. The number of monochromatic edges from vertex $i$ to column
$j$ is $N(1-M_{ij}x_i y_j)/2$. Conversely, every pair of sign vectors
determines a coloring of this form. It follows that
\begin{equation}\label{eq:mono}
        \delta_2(Q)=\frac{N}{2}\bigl(rc-\nu(M)\bigr).
\end{equation}
Set
\[
           a=r+2cN,\qquad d=\left\lfloor\frac{N(rc-T)}2\right\rfloor .
\]
Since $\delta_2(Q)$ is an integer, it is at most $d$ if and only if
$\nu(M)\ge T$. The desired equivalence follows from~\eqref{eq:sign}.
As $n\ge2$ and $1\le b\le m$, we have $0\le T\le rc$, whence
$0\le 2d\le Nrc\le a(a-1)$. The bound $H\le2(4n^2m^2+1)$ ensures
that the construction takes polynomial time. Both $a$ and $d$ depend
only on $n,m,b$.
\end{proof}

For a family of inputs $X_i$ with sign matrices $M_i$,
Corollary~\ref{cor:opt} and~\eqref{eq:mono} give
$rc-2\mu/N=\max_i\nu(M_i)$. By~\eqref{eq:incidence}
and~\eqref{eq:noise}, rounding $(rc-2\mu/N)/(2H^2)$ to the nearest
integer recovers $\max_i\mc(X_i)$.

We can now make the size bounds in Section~\ref{sec:conclude} explicit.
Let $u=s+h+1$, where $s$ is the maximum input length. Since $n,m\le s$
and $H=O(u^4)$, we have $r,c=O(u^5)$, $a=O(u^{10})$ and $B=O(u^{20})$.
Thus~\eqref{eq:size} gives $k=O(u^{360})$ and $|V(G)|=O(tu^{310})$.

\clearpage

\subsection{Starting from 3-SAT}\label{app:sat}

We give an explicit reduction from
3-SAT~\cite{GJ} to unweighted \maxcut{} via not-all-equal constraints.
Consider a formula with an explicit list of $n_0\ge1$ variables and
$m_0\ge1$ clauses of three literals each. Literals and clauses may be
repeated. We group formulas by $(n_0,m_0)$. Formulas with the same
variable list can be padded to a common positive number of clauses by
adding copies of $(x_1\lor\neg x_1\lor x_1)$.

Introduce an auxiliary variable $z_j$ for each clause $j$. For every
original or auxiliary variable, introduce two vertices, one for each
literal. Add a reference vertex $\bot$ common to all clauses. A
\emph{request} is a pair of vertices to be assigned different colors.
Include one request for each pair of complementary literals. For clause
$j$ of the form $(a\lor b\lor c)$, include a request for each pair of positions
in each of the two triples
\[
                   (a,b,z_j),\qquad(\bar z_j,c,\bot).
\]
We identify each literal with its vertex and count every occurrence
of a pair, even if its two entries coincide. There are $D=n_0+7m_0$
requests in all.

\begin{figure}[htbp]
\centering
\begin{tikzpicture}[x=1cm,y=1cm,line cap=round]
\draw[thin] (7.16,.17)--(7.16,2.59);
\node[annot] at (3.75,2.46) {Requests for a clause};
\node[annot] at (11.49,2.46) {Three edges for one request};
\coordinate (a) at (1.35,1.94);
\coordinate (bb) at (1.35,.52);
\coordinate (z) at (2.86,1.23);
\coordinate (nz) at (4.59,1.23);
\coordinate (c) at (6.1,1.94);
\coordinate (f) at (6.1,.52);
\draw[spine] (a)--(bb)--(z)--cycle (nz)--(c)--(f)--cycle;
\draw[broken line] (z)--(nz);
\node[dot,label=left:$a$] at (a) {};
\node[dot,label=left:$b$] at (bb) {};
\node[dot,label=above:$z_j$] at (z) {};
\node[dot,label=above:$\bar z_j$] at (nz) {};
\node[dot,label=right:$c$] at (c) {};
\node[dot,label=right:$\bot$] at (f) {};
\node[annot] at (3.74,.65) {opposite};
\draw[spine] (8.65,1.26)--(14.35,1.26);
\node[dot,label=above:$p$] at (8.65,1.26) {};
\node[active,label=above:$u_e$] at (10.55,1.26) {};
\node[active,label=above:$v_e$] at (12.45,1.26) {};
\node[dot,label=above:$q$] at (14.35,1.26) {};
\node[annot] at (11.49,.55) {$\text{maximum contribution}
=2+\mathbf{1}\{\chi(p)\ne\chi(q)\}$};
\end{tikzpicture}
\caption{The six requests associated with a clause appear on the left,
together with the dashed request for $z_j$ and $\bar z_j$. The right
panel shows the three edges representing a request $e=(p,q)$. If $p=q$,
these edges form a triangle.}
\label{fig:three-sat}
\end{figure}
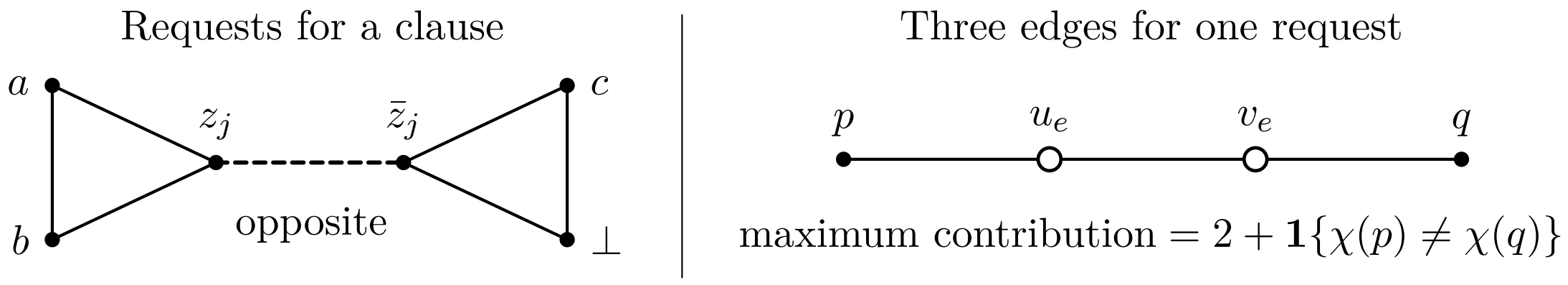

A coloring satisfies at most two of the three requests in a triple,
with equality if and only if both colors occur. Thus at most
$L=(n_0+m_0)+4m_0=n_0+5m_0$ requests can be satisfied. Equality requires
that complementary literals receive different colors and that both
colors occur in every triple. Interpret the color of $\bot$ as false.
If $a,b,c$ were all false, the first triple would force $z_j$ to be
true, making all three entries of the second triple false. Conversely,
given a satisfying assignment, set $z_j$ to true if and only if both
$a$ and $b$ are false. Both colors then occur in each triple. Thus the
bound $L$ is attained if and only if the formula is satisfiable.

For each request $e=(p,q)$, introduce two new vertices $u_e,v_e$ and
add the edges $pu_e,u_ev_e,v_eq$ (Figure~\ref{fig:three-sat}). Add no
other edges. For fixed endpoint colors $\chi(p),\chi(q)$, the maximum
number of these edges crossing the cut is $2+\mathbf{1}\{\chi(p)\ne\chi(q)\}$. Indeed,
all three can cross only if the endpoints have different colors.
Giving $u_e$ the color opposite to that of $p$ and $v_e$ the color of
$p$ always attains the bound. The new vertices are distinct for each
request, so repeated requests still give distinct edges. The resulting
simple graph and threshold $2D+L$ have parameters
\[
 n=4n_0+16m_0+1,\qquad m=3n_0+21m_0,\qquad b=3n_0+19m_0 .
\]
These depend only on $n_0,m_0$. Applying the preceding construction to
the cut instances yields a graph with a completion within budget if and
only if at least one of the input formulas is satisfiable.

\clearpage

\section{A direct compression argument}\label{app:advice}

We give a direct counting proof that a polynomial compression would
imply $\collapse$. The proof uses small sets of no-instances as advice.
For the general theory, see Fortnow and Santhanam~\cite{FS}, Bodlaender,
Jansen and Kratsch~\cite{BJK} and the domination argument of Dell~\cite{Dell}.

Suppose that a polynomial compression exists. Fix a length $s$ and
restrict attention to valid strings of length $s$ in one equivalence
class. Let $f$ apply the construction and then the compression to a
$t$-tuple of these strings, allowing repetitions. The output belongs
to a fixed language if and only if some entry is a yes-instance. Its
length is $O((s+\log t)^c)$ for a fixed integer $c\ge1$, uniformly over
all classes. Put $t=(s+2)^{c+1}$. For all sufficiently large $s$ the
output has fewer than $t$ bits, so there are at most $2^t-1$ possible
outputs. For the finitely many smaller lengths we use truth tables as
advice.

\paragraph{Certificates of nonmembership.}
A set $A$ of no-instances in the class \emph{covers} a string $x$ in
the class if there exist tuples $g,r$ such that
\begin{equation}\label{eq:certificate}
 x\text{ occurs in }g,\qquad
 g\in(A\cup\{x\})^t,\qquad r\in A^t,\qquad f(g)=f(r).
\end{equation}
Since every entry of $r$ is a no-instance, equality of the outputs
implies that $x$ is a no-instance. To check the equality, the verifier
evaluates $f$ twice and compares the outputs. It need not decide
membership in the target language.

\paragraph{Averaging.}
Let $U$ be the nonempty set of no-instances still to be covered. Fix
$z\in U$. For $a=(a_1,\ldots,a_t)\in U^t$, put $A(a)=\{z,a_1,\ldots,a_t\}$.
For each of the $2^t$ subsets of positions, keep the entries of $a$
in the subset and replace the others by $z$. Two distinct subsets give
the same output under $f$. Choose a position $i$ belonging to just one
of them. Let $g$ be the tuple retaining $a_i$ and $r$ the other tuple.
By~\eqref{eq:certificate}, $\{z\}\cup\{a_j\mid j\ne i\}$ covers $a_i$,
even if the tuples coincide.

Write $a[i\gets u]$ for the tuple obtained by replacing $a_i$ by $u$.
For each $(a,u)\in U^t\times U$ there is thus an $i$ such that
$A(a[i\gets u])$ covers $a_i$. For fixed $i$ the map
$(a,u)\mapsto(a[i\gets u],a_i)$ is an involution. Let $C(a)$ denote the
number of elements of $U$ covered by $A(a)$. Applying the involution gives
\[
 \begin{aligned}
  |U|^{t+1}
  &\le\sum_{i=1}^{t}\sum_{a\in U^t}\sum_{u\in U}
  \mathbf{1}\{A(a[i\gets u])\text{ covers }a_i\}\\
  &= t\sum_{a\in U^t} C(a).
 \end{aligned}
\]
Thus some set $A(a)$ of at most $t+1$ strings covers at least $|U|/t$
elements of $U$.

\paragraph{Advice length.}
Retain such a set and remove the strings it covers. Since
$(1-1/t)^t\le1/2$, each block of $t$ rounds removes at least half the
remaining strings.
There are at most $2^s$ strings initially, so $t(s+1)$ rounds suffice.
The union of the retained sets preserves all certificates and contains
at most $t(s+1)(t+1)$ strings per class. There are polynomially many
classes.

A verifier for the complement accepts invalid encodings outright.
For a valid input it guesses $g,r$ and checks~\eqref{eq:certificate}
using the advice for the appropriate class. Both the advice length
and the running time are polynomial in $s$. Hence the source language
belongs to $\mathrm{coNP}/\mathrm{poly}$. For a polynomial-time many-one
reduction we concatenate the advice for all possible output lengths.
The NP-completeness of the source language now implies $\collapse$.

\clearpage

\phantomsection


\addcontentsline{toc}{section}{References}
\begin{thebibliography}{99}
\setlength{\itemsep}{5pt plus 1pt}
\setlength{\parsep}{0pt}
\raggedright

\bibitem{ASS}
N.~R. Aravind, R.~B. Sandeep and Naveen Sivadasan.
Dichotomy results on the hardness of $H$-free edge modification problems.
\emph{SIAM Journal on Discrete Mathematics} 31(1), 542--561,~2017.

\bibitem{BJK}
Hans L. Bodlaender, Bart M.~P. Jansen and Stefan Kratsch.
Kernelization lower bounds by cross-composition.
\emph{SIAM Journal on Discrete Mathematics} 28(1), 277--305,~2014.

\bibitem{Cai}
Leizhen Cai.
Fixed-parameter tractability of graph modification problems for
hereditary properties.
\emph{Information Processing Letters} 58(4), 171--176,~1996.

\bibitem{CC}
Leizhen Cai and Yufei Cai.
Incompressibility of $H$-free edge modification problems.
\emph{Algorithmica} 71(3), 731--757,~2015.

\bibitem{CRSY}
Yixin Cao, Ashutosh Rai, R.~B. Sandeep and Junjie Ye.
A polynomial kernel for diamond-free editing.
\emph{Algorithmica} 84(1), 197--215,~2022.

\bibitem{Dell}
Holger Dell.
AND-compression of NP-complete problems: Streamlined proof and minor
observations.
\emph{Algorithmica} 75(2), 403--423,~2016.

\bibitem{FS}
Lance Fortnow and Rahul Santhanam.
Infeasibility of instance compression and succinct PCPs for NP.
\emph{Journal of Computer and System Sciences} 77(1), 91--106,~2011.

\bibitem{GJ}
Michael R. Garey and David S. Johnson.
\emph{Computers and Intractability: A Guide to the Theory of
NP-Completeness}. W.~H. Freeman,~1979.

\bibitem{GJS}
Michael R. Garey, David S. Johnson and Larry J. Stockmeyer.
Some simplified NP-complete graph problems.
\emph{Theoretical Computer Science} 1(3), 237--267,~1976.

\bibitem{GV}
Nicolas Gillis and Stephen A. Vavasis.
On the complexity of robust PCA and $\ell_1$-norm low-rank matrix
approximation.
\emph{Mathematics of Operations Research} 43(4), 1072--1084,~2018.

\bibitem{MS}
D\'aniel Marx and R.~B. Sandeep.
Incompressibility of $H$-free edge modification problems:
Towards a dichotomy.
\emph{Journal of Computer and System Sciences} 125, 25--58,~2022.

\bibitem{YKC}
Hanchun Yuan, Yuping Ke and Yixin Cao.
Polynomial kernels for paw-free edge modification problems.
\emph{Theoretical Computer Science} 891, 1--12,~2021.

\end{thebibliography}
\end{document}